\documentclass[%
    reprint,
    nofootinbib,
    amsmath,amssymb,
    aps,
    prd,
    floatfix,
]{revtex4-2}

\usepackage{graphicx}
\usepackage{dcolumn}
\usepackage{bm}
\usepackage{hyperref}

\usepackage{color}
\usepackage{enumitem}
\usepackage{booktabs}
\usepackage{siunitx}

\begin{document}

\preprint{APS/123-QED}

\title{RockCube: A meter-scale natural observatory for ultra-high-energy neutrinos with billion-year exposure}

\author{Jinhong Shen}
\email{jinhong\_shen@stu.pku.edu.cn}
\affiliation{School of Physics and State Key Laboratory of Nuclear Physics and Technology, Peking University, Beijing 100871, China}

\author{Leyun Gao}
\email{seeson@pku.edu.cn}
\affiliation{School of Physics and State Key Laboratory of Nuclear Physics and Technology, Peking University, Beijing 100871, China}

\author{Youpeng Wu}
\email{youpeng.wu@cern.ch}
\affiliation{School of Physics and State Key Laboratory of Nuclear Physics and Technology, Peking University, Beijing 100871, China}

\author{Rongfeng Zhang}
\affiliation{School of Physics and State Key Laboratory of Nuclear Physics and Technology, Peking University, Beijing 100871, China}

\author{Chen Zhou}
\affiliation{School of Physics and State Key Laboratory of Nuclear Physics and Technology, Peking University, Beijing 100871, China}

\author{Qite Li}
\email{liqt@pku.edu.cn}
\affiliation{School of Physics and State Key Laboratory of Nuclear Physics and Technology, Peking University, Beijing 100871, China}

\author{Qiang Li}
\email{qliphy0@pku.edu.cn}
\affiliation{School of Physics and State Key Laboratory of Nuclear Physics and Technology, Peking University, Beijing 100871, China}


\begin{abstract}
Minerals can preserve damage from nuclear recoils over geological timescales. Previous paleo-detector studies have explored using these records to search for dark matter and reconstruct past atmospheric neutrino fluxes. We introduce RockCube, a new paleo-detector concept for identifying individual cosmic electron-antineutrino interactions in ancient rocks. Its defining idea is to use the spatial correlation among nuclear recoils from a single Glashow resonance shower as the event signature. In simulations using halite as a benchmark, these recoils form an elongated distribution concentrated near the shower axis. The recoil pattern provides a basis for experimental tests of whether preserved tracks can reveal individual Glashow resonance events in the geological record.
\end{abstract}

\maketitle

\section{Introduction}

Cosmic neutrinos carry information from distant sources because they are electrically neutral and interact weakly with matter. Their small interaction cross sections also make them difficult to detect. Near $6.3~\mathrm{PeV}$, however, electron antineutrinos can produce an on-shell $W^-$ boson in collisions with electrons, enhancing the cross section through the Glashow resonance~\cite{Glashow:1960zz,IceCube:2021rpz}. The astrophysical flux at this energy is low, so Glashow events remain rare. IceCube uses a large instrumented volume of ice to observe such interactions in real time~\cite{IceCube:2013cdw,IceCube:2013low,IceCube:2021rpz}. We propose RockCube as a complementary search for ultra-high-energy cosmic neutrinos using meter-scale volumes of ancient rock exposed over geological timescales.

\begin{figure}
\centering
\includegraphics[width=\columnwidth]{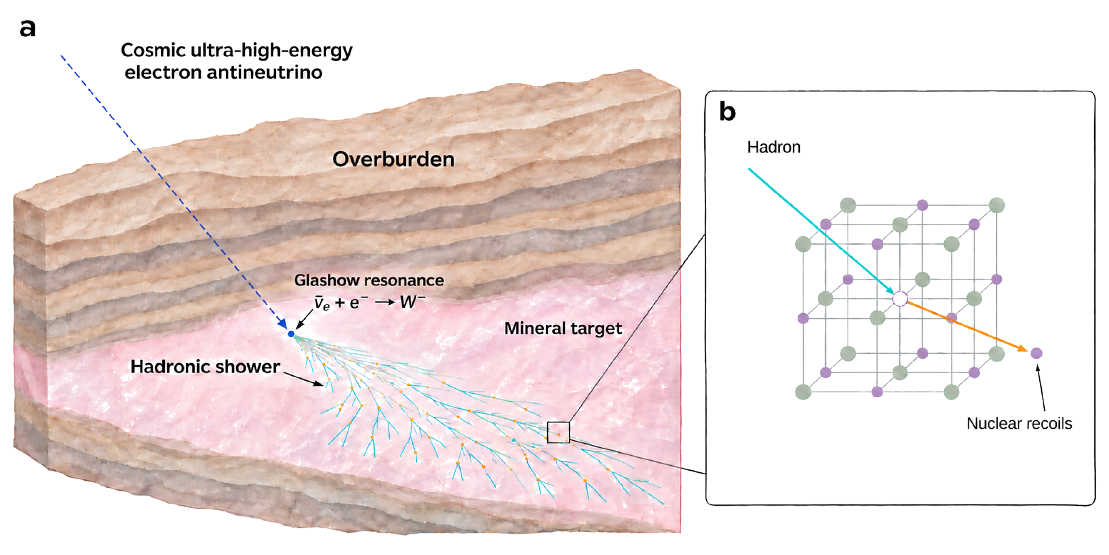}
\caption{Schematic of a Glashow resonance event ($\bar\nu_e+e^-\to W^-$) in halite. (a) The resonantly produced $W^-$ boson decays promptly, initiating an extensive hadronic shower. (b) Zoomed-in view of the induced nuclear recoils, whose damage tracks can be retained in natural minerals~\cite{Jordan:2020gxx}.}
\label{fig:glashow}
\end{figure}

The geological exposure of a paleo-detector relies on the persistence of nuclear-recoil damage in the mineral lattice. Previous studies have proposed using accumulated tracks to search for dark matter and probe past atmospheric neutrino and cosmic-ray fluxes~\cite{Drukier:2018pdy,Edwards:2018hcf,Jordan:2020gxx,Caccianiga:2024otm}. Track-length spectra help distinguish recoil populations of different origins. RockCube adds spatial information by examining how the abundance of long recoil tracks varies across a rock. As illustrated in Fig.~\ref{fig:glashow}, a shower from an individual Glashow resonance event could leave an elongated concentration of such tracks. Comparing track lengths and densities across mineral samples could help distinguish this candidate signature from backgrounds.

In this work, we investigate whether this spatial signature could support a search for ultra-high-energy cosmic electron antineutrinos in ancient rocks. Using halite as a benchmark, we examine how the predicted recoil yield varies across the shower and identify the range in which the signal extends beyond the modeled background spectra. We conclude by discussing what would be needed to locate a candidate shower and read out its tracks.

\section{Simulation}

We model the hadronic Glashow channel, $\bar\nu_e+e^-\to W^-\to\mathrm{hadrons}$, which peaks at an antineutrino energy of $6.3~\mathrm{PeV}$ for electrons at rest. The rate calculation uses the cross section $\sigma_{\mathrm{res}}(E)$ from Ref.~\cite{Barger:2014iua}, where $E$ is the incident antineutrino energy. The electron-flavour flux is taken from IceCube's broken power-law fit~\cite{IceCube:2025tgp}. A ratio of $\bar\nu_e:\nu_e=1:3.5$ gives an electron-antineutrino fraction of $2/9$~\cite{Barger:2014iua}. The flux model neglects attenuation of downward-going antineutrinos in the overburden. For an exposure time $T$ and $N$ target electrons, the expected interaction count is
\begin{equation}
N_{\mathrm{G}}=TN\int \sigma_{\mathrm{res}}(E)\,\Phi(E)\,\mathrm{d}E,
\end{equation}
where $\Phi(E)$ is the differential electron-antineutrino flux at the target, integrated over solid angle and averaged over the exposure. For $10^3~\mathrm{m^3}$ of halite, $N_{\mathrm{G}}=2.03$ over $10~\mathrm{Myr}$ and $N_{\mathrm{G}}=203$ over $1~\mathrm{Gyr}$ at the same mean flux.

For signal simulation, we generate 100 prompt hadronic $W^-$ decays at resonance with \textsc{Pythia 8.317}~\cite{Bierlich:2022pfr}. The decay products are transported with \textsc{Geant4 11.4.1}~\cite{GEANT4:2002zbu,Allison:2006ve,Allison:2016lfl}, using \textsc{FTFP\_BERT\_HP}, electromagnetic option 4, and upper energy limits of $20~\mathrm{PeV}$. The shower simulation uses a halite cylinder $10~\mathrm{m}$ in diameter and $20~\mathrm{m}$ high, separate from the $10^3~\mathrm{m^3}$ rate benchmark. The vertex lies on the cylinder axis, $3~\mathrm{m}$ below the top, and the $W^-$ momentum points along the axis. Transport excludes secondaries born below $1~\mathrm{MeV}$ and stops when their kinetic energy falls below the same threshold.

To sample the shower profile, we place the coordinate origin at the geometric center of the halite cylinder and orient the positive $z$ axis along the $W^-$ momentum. In this frame, the interaction vertex lies at $(0,0,-7)~\mathrm{m}$. Three on-axis samples are centered at $z=-6$, $-5$, and $-2~\mathrm{m}$. A fourth sample at $(0.05,0,-5)~\mathrm{m}$ probes the transverse profile. Each sampling volume measures $1\times1\times5~\mathrm{cm^3}$, and the recoil counts are normalized to $10~\mathrm{g}$ using a halite density of $2.16~\mathrm{g/cm^3}$.

We estimate recoil ranges by integrating the inverse stopping power in halite with the PRImuS framework~\cite{galelli_2026_23736870,Caccianiga:2024otm,Galelli:2025gss,Galelli:2025cwl}. The tables are extended beyond $Z=51$ to include heavy daughters from radiogenic $\alpha$ decays. For radiogenic backgrounds, we assume $1~\mathrm{ppb}$ of $^{238}\mathrm{U}$ by mass, conservatively above the benchmarks in Ref.~\cite{PhysRevD.101.103017}, and simulate fission with \textsc{paleopy}~\cite{Edwards:2018paleopy}.

We model the underground muon flux with \textsc{MCEq}~\cite{Fedynitch:2015mceq} and \textsc{MUTE}~\cite{Fedynitch:2021mute,Woodley:2024mute} for a flat, $3~\mathrm{km}$ standard-rock overburden ($7.95~\mathrm{km}$ water equivalent), holding the flux and overburden fixed over the exposure. The sample comprises 66,432 muons with kinetic energies from $0.1$ to $10^5~\mathrm{GeV}$ and zenith angles up to $55.4^\circ$, with a positive-muon fraction of 0.56. The geometry consists of a $1~\mathrm{m}$-radius halite sphere embedded in a $2~\mathrm{m}$-radius rock sphere. This calculation uses \textsc{Geant4 11.2.0} with the signal physics list and electromagnetic option and a $1~\mathrm{MeV}$ electromagnetic transport cutoff. Nuclear recoils with $A\geq5$ and birth energies above $1~\mathrm{keV}$ are recorded. We convert recoil energies to ranges using isotope-dependent continuous slowing-down approximation (CSDA) tables for halite and weight the spectra to $1~\mathrm{mg}$ and $1~\mathrm{Gyr}$.

As a separate high-energy muon benchmark, we simulate one $10~\mathrm{PeV}$ $\mu^+$ with the signal simulation's energy threshold. The atmospheric neutrino range spectrum is digitized from Ref.~\cite{Jordan:2020gxx}.

\section{Results and discussions}

\begin{figure*}
\centering
\includegraphics[width=0.9\linewidth]{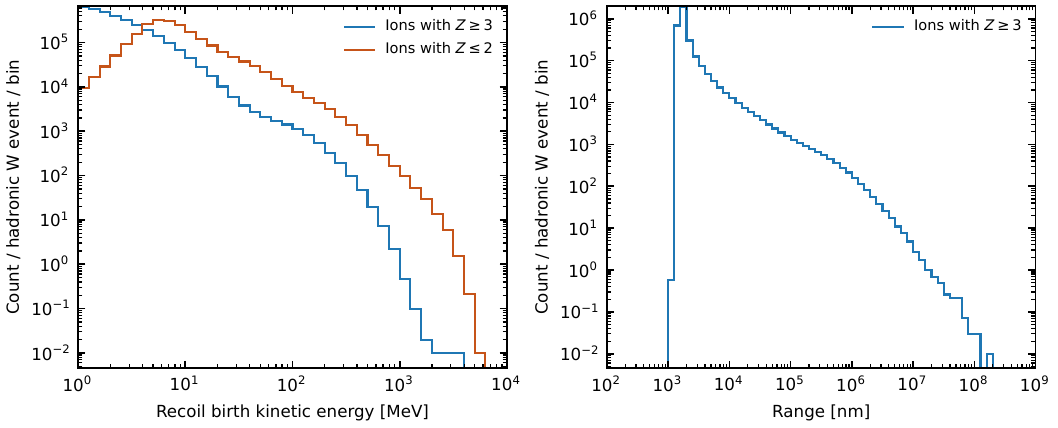}
\caption{Nuclear recoil spectra induced by hadronic $W^-$ decays from Glashow events in halite. The left panel shows recoil birth kinetic energies for nuclei with $Z\geq3$ and light ions with $Z\leq2$. The right panel shows the estimated range spectrum for ions with $Z\geq3$, obtained from the range--energy tables following Refs.~\cite{Caccianiga:2024otm,Galelli:2025gss,Galelli:2025cwl}.}
\label{fig:spectra}
\end{figure*}

Fig.~\ref{fig:spectra} shows the birth-energy spectrum and estimated ranges of recoils with birth kinetic energies above $1~\mathrm{MeV}$. Unless otherwise specified, signal yields are averaged over the 100 simulated hadronic Glashow events and quoted per event. The connection between ion range and observable damage depends on the recoil species, its energy, and the target mineral. For instance, carbon ions at $11.1~\mathrm{MeV/u}$ have been shown to produce observable damage in LiF~\cite{pssc.200673839}. The minimum atomic number for producing readable tracks in halite remains uncertain. We therefore use $Z\geq3$ as a benchmark and examine how the predicted yield changes as the minimum $Z$ is raised.

\begin{figure}
\centering
\includegraphics[width=\linewidth]{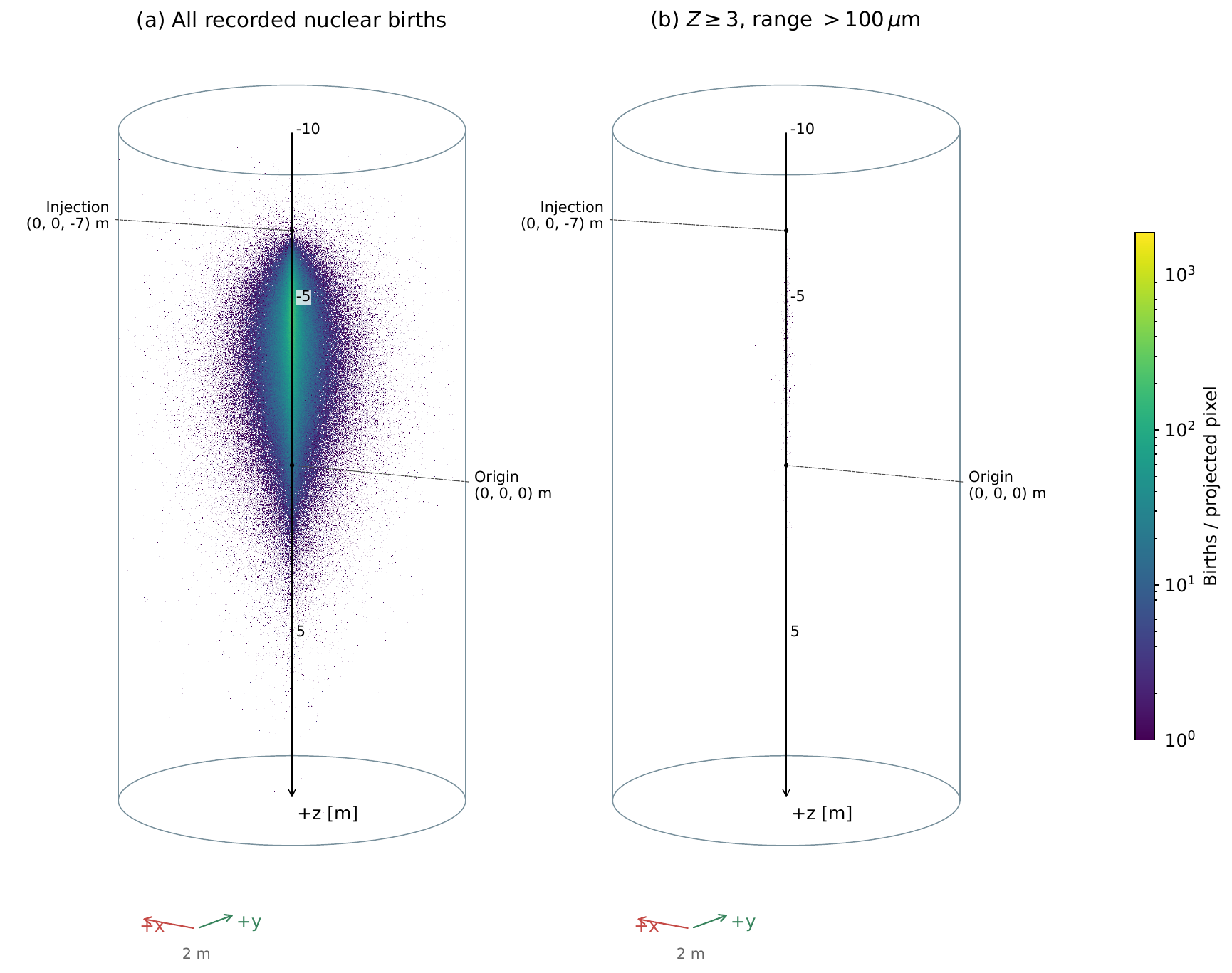}
\caption{Projected recoil birth positions in one hadronic Glashow event in halite. Panel (a) shows all recorded nuclear births, and panel (b) shows those with $Z\geq3$ and estimated ranges above $100~\unit{\micro\metre}$. The shower propagates along the positive $z$ axis from the injection point at $(0,0,-7)~\mathrm{m}$. Color indicates the number of births per projected pixel.}
\label{fig:nuclei_recoil_birth}
\end{figure}

Fig.~\ref{fig:nuclei_recoil_birth} shows the spatial distribution of recoil births in one simulated event, including the subset with $Z\geq3$ and estimated ranges above $100~\unit{\micro\metre}$. The distribution extends over several meters along the shower axis. To quantify how the predicted long-range recoil yield varies across this region, we evaluate four sampling volumes relative to the simulated vertex and axis.

\begin{figure}
\centering
\includegraphics[width=\linewidth]{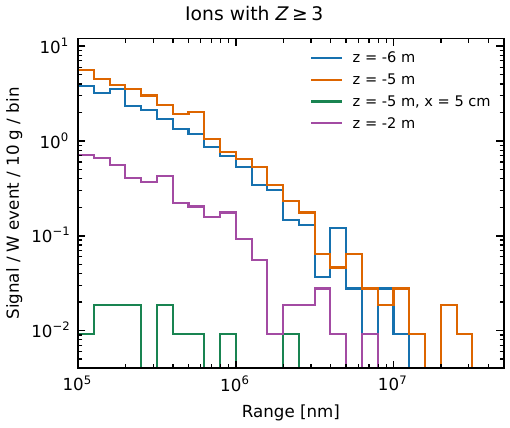}
\caption{Estimated recoil range spectra for $Z\geq3$ at four positions in halite. Yields in $10\times10\times50~\mathrm{mm^3}$ sampling volumes are averaged per hadronic Glashow event and normalized to $10~\mathrm{g}$.}
\label{fig:samples}
\end{figure}

\begin{table}[t]
\caption{Mean number of recoils with $Z\geq3$ and estimated ranges of at least $100~\unit{\micro\metre}$ per hadronic Glashow event, normalized to $10~\mathrm{g}$. Sample centers are given relative to the center of the simulated cylinder.}
\label{tab:sampling}
\begin{ruledtabular}
\begin{tabular}{lr}
$(x,y,z)/\mathrm{mm}$ & Recoils \\
\midrule
$(0,0,-6000)$  & 22.54\\
$(0,0,-5000)$  & 30.94\\
$(50,0,-5000)$ &  0.12\\
$(0,0,-2000)$  &  4.13\\
\end{tabular}
\end{ruledtabular}
\end{table}

Fig.~\ref{fig:samples} and Tab.~\ref{tab:sampling} show the estimated range spectra and yields in the four volumes. Of the on-axis positions sampled, $z=-5~\mathrm{m}$ gives the highest mean yield, about 31 recoils with estimated ranges of at least $100~\unit{\micro\metre}$ per event per $10~\mathrm{g}$. The mean falls to 0.12 at the same depth just $5~\mathrm{cm}$ off axis. The steep transverse gradient makes the yield sensitive to where the sample intersects the shower.

\begin{table}[t]
\caption{Element-resolved recoil yields with range $\geq 100~\unit{\micro\metre}$ in the entire halite cylinder. Isotopes are grouped by atomic number $Z$. No recoils with $Z\geq18$ reach the range threshold.}
\label{tab:elemental_recoils}
\begin{ruledtabular}
\begin{tabular}{crr}
\midrule
$Z$ & counts over $100~\unit{\micro\metre}$& mean range ($\unit{\micro\metre}$)\\
\midrule
3& 1121.62
& 474.1\\
4& 482.49
& 436.6\\
5& 1904.85
&508.6\\
6& 2820.91
& 381.8\\
7& 729.32&251.0\\
8& 0.39
&177.3\\
9& 0.01
&126.5\\
10& 0.01
&162.9\\
11& 0.26
&1046.6\\
12-16& 0
&
0\\
17& 0.15&914.4\\
18-20& 0
&0\\
\end{tabular}
\end{ruledtabular}
\end{table}

Tab.~\ref{tab:elemental_recoils} gives the elemental composition of the long-range recoils in the full cylinder. Nearly all recoils that pass the benchmark selection have $3\leq Z\leq7$. To quantify how the predicted yield in each sampling volume depends on the atomic-number threshold, we vary $Z_{\min}$ and define
\begin{equation}
F(Z_{\min})=
\frac{N(R\geq100~\unit{\micro\metre},\,Z\geq Z_{\min})}
{N(R\geq100~\unit{\micro\metre},\,Z\geq3)}.
\end{equation}
Here $R$ is the estimated recoil range, and $N(\cdot)$ counts recoils satisfying the indicated cuts, summed over 100 events in each sampling volume.

\begin{figure}
\centering
\includegraphics[width=1\linewidth]{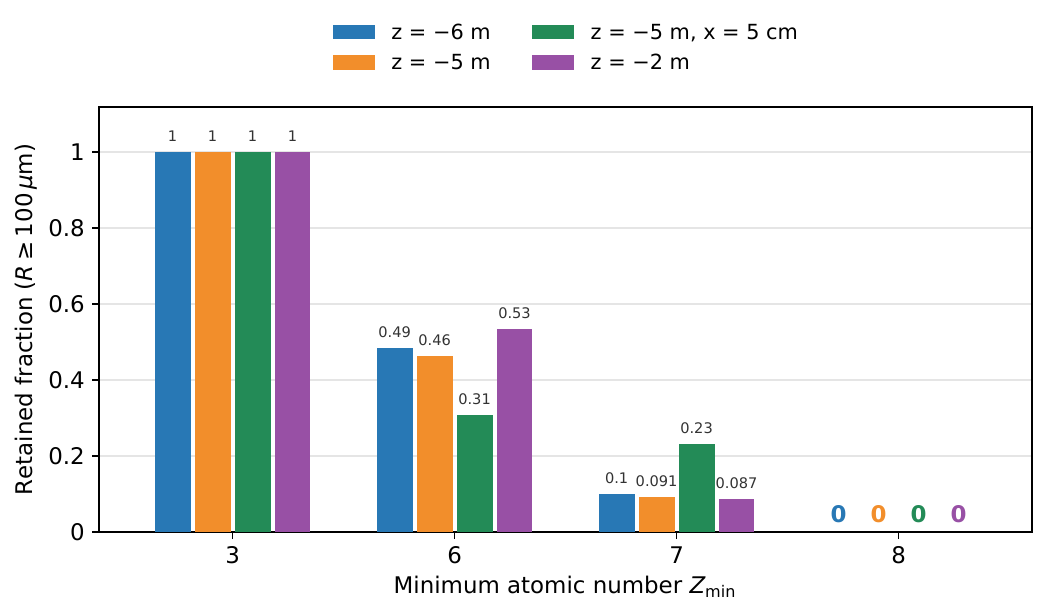}
\caption{Retained fraction $F(Z_{\min})$ of long-range recoils in four $10\times10\times50~\mathrm{mm^3}$ sampling volumes. Fractions are normalized to $Z\geq3$.}
\label{fig:zmin_acceptance}
\end{figure}

As shown in Fig.~\ref{fig:zmin_acceptance}, requiring $Z\geq6$ retains $31$--$53\%$ of the long-range population, whereas requiring $Z\geq7$ retains $9$--$23\%$. No qualifying entries with $Z\geq8$ were observed in these volumes. This simplified acceptance model underscores the need to determine whether low-$Z$ recoils produce geologically preserved, readable damage tracks.

\begin{figure*}
\centering
\includegraphics[width=0.9\linewidth]{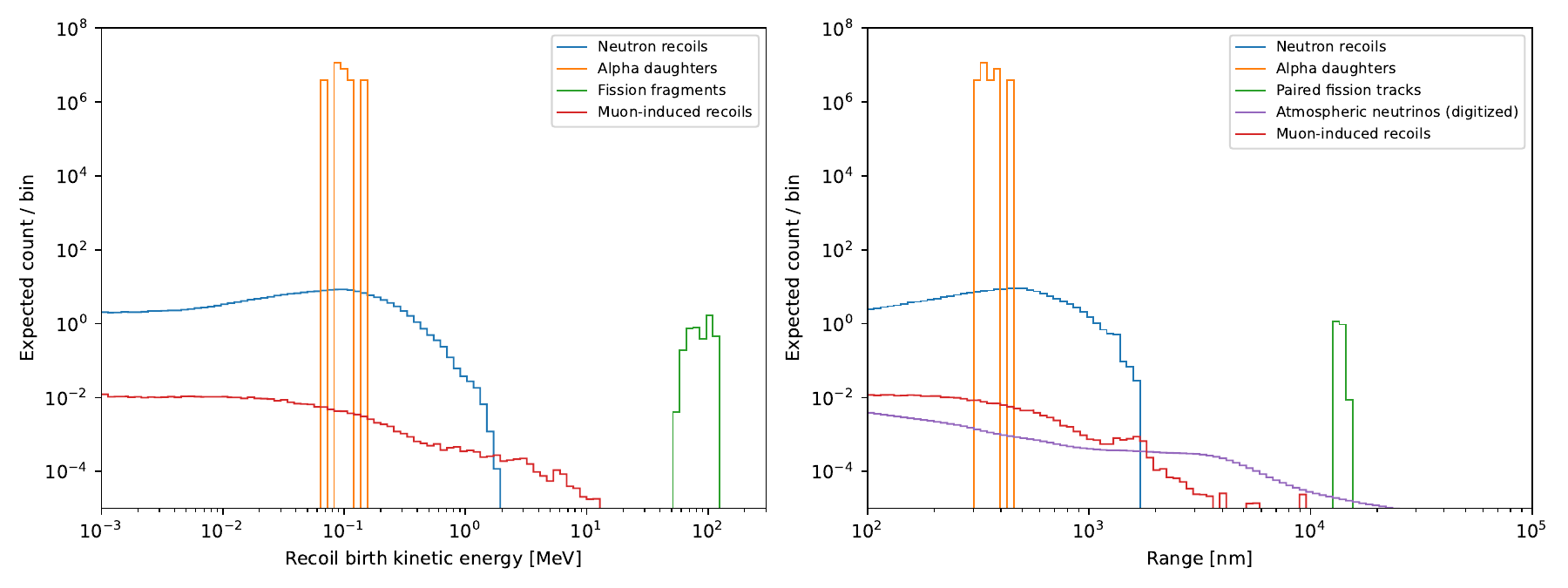}
\caption{Modeled recoil backgrounds for $1~\mathrm{mg}$ of halite over $10~\mathrm{Myr}$. The left panel shows birth kinetic energies, and the right panel shows estimated ranges. Radiogenic contributions are evaluated at a uranium concentration of $1~\mathrm{ppb}$. The right panel also includes the atmospheric neutrino contribution digitized from Ref.~\cite{Jordan:2020gxx}.}
\label{background}
\end{figure*}

For comparison, Fig.~\ref{background} shows the modeled background spectra for a $1~\mathrm{mg}$ halite sample over $10~\mathrm{Myr}$. The muon-induced spectrum is rescaled from the $1~\mathrm{Gyr}$ normalization used in the simulation. These spectra characterize the modeled contributions. An estimate of the background above the signal threshold for a $10~\mathrm{g}$ sample requires a bound on their long-range tails.

\begin{figure*}
\centering
\includegraphics[width=0.9\linewidth]{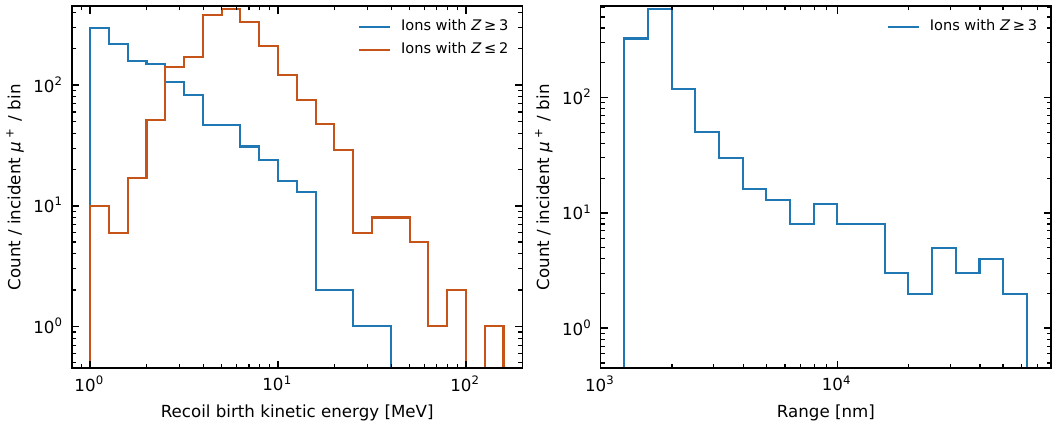}
\caption{Simulated nuclear recoils from one $10~\mathrm{PeV}$ $\mu^+$ in halite. The left panel shows birth kinetic energies for ions with $Z\geq3$ and $Z\leq2$. The right panel shows estimated ranges for ions with $Z\geq3$.}
\label{fig:single_high_energy_muon}
\end{figure*}

Fig.~\ref{fig:single_high_energy_muon} shows the recoil spectra from the single $10~\mathrm{PeV}$ muon benchmark. A flux-weighted study of muon showers would be needed to estimate the rate of rare events that pass the signal selection.

The ranges shown for the modeled backgrounds in Fig.~\ref{background} lie below the $100~\unit{\micro\metre}$ threshold. The single $10~\mathrm{PeV}$ muon benchmark also produces no $Z\geq3$ recoils above that threshold (Fig.~\ref{fig:single_high_energy_muon}). The Glashow shower produces recoils above that threshold, with a much higher yield on axis than in the off-axis sample at the same depth (Tab.~\ref{tab:sampling}). One possible approach to distinguishing a Glashow shower from background is therefore to select long recoil tracks and compare their abundance across samples. Samples along a candidate axis test the extent of the excess, while samples at transverse offsets test how sharply the yield falls away from the axis.

\section{Summary and outlook}

RockCube explores whether ancient rocks can preserve the recoil pattern of an individual Glashow resonance event. The interaction-rate estimate for halite illustrates the benefit of geological exposure. In the shower simulations, long-range nuclear recoils concentrate near the shower axis, and their yield depends strongly on sampling position and recoil species. The simulated pattern motivates comparing samples along and across a candidate axis. The sampling analysis assumes a known shower axis. A practical search also needs a way to locate candidate showers.

The modeled backgrounds generally produce shorter recoils than the Glashow signal. Recoil range and spatial concentration therefore provide complementary criteria for identifying a candidate event. The background assessment still needs to establish how often rare events, including energetic muon showers, produce a similar pattern. Dedicated measurements at a deep-underground facility such as the China Jinping Underground Laboratory (CJPL)~\cite{Liu:2016JUNA} could help constrain these backgrounds.

Optical microscopy offers a possible route to reading out recoil tracks. PRImuS has demonstrated automated track reconstruction in obsidian and developed an etching protocol for halite~\cite{galelli2026endtoendexperimentalpipelineautomated}. Applying these techniques to a bulk sample requires establishing how much material can be read out in practice~\cite{galelli2026investigatingpasthighenergyfluxes}. Ion irradiation at facilities such as HIAF~\cite{An_2025} could help establish which recoils leave readable tracks in candidate minerals. Track-preservation and readout measurements, together with a background estimate and a search strategy, would allow the expected interaction count to be translated into a detectable yield.

\begin{acknowledgments}
This work is supported in part by the National Natural Science Foundation of China (Grant No.~12325504) and the Fundamental and Interdisciplinary Disciplines Breakthrough Plan of the Ministry of Education of China (Grant No.~JYB2025XDXM204).
\end{acknowledgments}


\makeatletter
\def\@bibstyle{rockcube-apsrev4-2}
\makeatother
\bibliography{rockcube}

@article{Glashow:1960zz,
    author = {Glashow, Sheldon L.},
    doi = {10.1103/PhysRev.118.316},
    journal = {Phys. Rev.},
    pages = {316--317},
    title = {{Resonant Scattering of Antineutrinos}},
    volume = {118},
    year = {1960}
}

@article{IceCube:2021rpz,
    archiveprefix = {arXiv},
    author = {Aartsen, M. G. and others},
    collaboration = {IceCube},
    doi = {10.1038/s41586-021-03256-1},
    eprint = {2110.15051},
    journal = {Nature},
    note = {[Erratum: Nature 592, E11 (2021)]},
    number = {7849},
    pages = {220--224},
    primaryclass = {hep-ex},
    title = {{Detection of a particle shower at the Glashow resonance with IceCube}},
    volume = {591},
    year = {2021}
}

@article{IceCube:2013cdw,
    archiveprefix = {arXiv},
    author = {Aartsen, M. G. and others},
    collaboration = {IceCube},
    doi = {10.1103/PhysRevLett.111.021103},
    eprint = {1304.5356},
    journal = {Phys. Rev. Lett.},
    pages = {021103},
    primaryclass = {astro-ph.HE},
    title = {{First observation of PeV-energy neutrinos with IceCube}},
    volume = {111},
    year = {2013}
}

@article{IceCube:2013low,
    archiveprefix = {arXiv},
    author = {Aartsen, M. G. and others},
    collaboration = {IceCube},
    doi = {10.1126/science.1242856},
    eprint = {1311.5238},
    journal = {Science},
    pages = {1242856},
    primaryclass = {astro-ph.HE},
    title = {{Evidence for High-Energy Extraterrestrial Neutrinos at the IceCube Detector}},
    volume = {342},
    year = {2013}
}

@article{Drukier:2018pdy,
    archiveprefix = {arXiv},
    author = {Drukier, Andrzej K. and Baum, Sebastian and Freese, Katherine and G{\'o}rski, Maciej and Stengel, Patrick},
    doi = {10.1103/PhysRevD.99.043014},
    eprint = {1811.06844},
    journal = {Phys. Rev. D},
    number = {4},
    pages = {043014},
    primaryclass = {astro-ph.CO},
    reportnumber = {NORDITA-2018-117, LCTP-18-25},
    title = {{Paleo-detectors: Searching for Dark Matter with Ancient Minerals}},
    volume = {99},
    year = {2019}
}

@article{Edwards:2018hcf,
    archiveprefix = {arXiv},
    author = {Edwards, Thomas D. P. and Kavanagh, Bradley J. and Weniger, Christoph and Baum, Sebastian and Drukier, Andrzej K. and Freese, Katherine and G{\'o}rski, Maciej and Stengel, Patrick},
    doi = {10.1103/PhysRevD.99.043541},
    eprint = {1811.10549},
    journal = {Phys. Rev. D},
    number = {4},
    pages = {043541},
    primaryclass = {hep-ph},
    reportnumber = {NORDITA-2018-119; LCTP-18-26},
    title = {{Digging for dark matter: Spectral analysis and discovery potential of paleo-detectors}},
    volume = {99},
    year = {2019}
}

@article{Jordan:2020gxx,
    archiveprefix = {arXiv},
    author = {Jordan, Johnathon R. and Baum, Sebastian and Stengel, Patrick and Ferrari, Alfredo and Morone, Maria Cristina and Sala, Paola and Spitz, Joshua},
    doi = {10.1103/PhysRevLett.125.231802},
    eprint = {2004.08394},
    journal = {Phys. Rev. Lett.},
    number = {23},
    pages = {231802},
    primaryclass = {hep-ph},
    title = {{Measuring Changes in the Atmospheric Neutrino Rate Over Gigayear Timescales}},
    volume = {125},
    year = {2020}
}

@article{Caccianiga:2024otm,
    archiveprefix = {arXiv},
    author = {Caccianiga, Lorenzo and Apollonio, Lorenzo and Mariani, Federico Maria and Magnani, Paolo and Galelli, Claudio and Veutro, Alessandro},
    doi = {10.1103/PhysRevD.110.L121301},
    eprint = {2405.04908},
    journal = {Phys. Rev. D},
    number = {12},
    pages = {L121301},
    primaryclass = {astro-ph.HE},
    title = {{Sedimentary rocks from Mediterranean drought in the Messinian age as a probe of the past cosmic ray flux}},
    volume = {110},
    year = {2024}
}

@article{Barger:2014iua,
    archiveprefix = {arXiv},
    author = {Barger, V. and Fu, Lingjun and Learned, J. G. and Marfatia, D. and Pakvasa, S. and Weiler, T. J.},
    doi = {10.1103/PhysRevD.90.121301},
    eprint = {1407.3255},
    journal = {Phys. Rev. D},
    pages = {121301},
    primaryclass = {astro-ph.HE},
    title = {{Glashow resonance as a window into cosmic neutrino sources}},
    volume = {90},
    year = {2014}
}

@article{IceCube:2025tgp,
    archiveprefix = {arXiv},
    author = {Abbasi, R. and others},
    collaboration = {IceCube},
    doi = {10.1103/2gh9-d4q7},
    eprint = {2507.22233},
    journal = {Phys. Rev. Lett.},
    pages = {121002},
    primaryclass = {astro-ph.HE},
    title = {{Evidence for a Spectral Break or Curvature in the Spectrum of Astrophysical Neutrinos from 5 TeV--10 PeV}},
    volume = {136},
    year = {2026}
}

@article{Bierlich:2022pfr,
    archiveprefix = {arXiv},
    author = {Bierlich, Christian and others},
    doi = {10.21468/SciPostPhysCodeb.8},
    eprint = {2203.11601},
    journal = {SciPost Phys. Codeb.},
    pages = {8},
    primaryclass = {hep-ph},
    reportnumber = {LU-TP 22-16, MCNET-22-04, FERMILAB-PUB-22-227-SCD},
    title = {{A comprehensive guide to the physics and usage of PYTHIA 8.3}},
    volume = {2022},
    year = {2022}
}

@article{GEANT4:2002zbu,
    author = {Agostinelli, S. and others},
    collaboration = {GEANT4},
    doi = {10.1016/S0168-9002(03)01368-8},
    journal = {Nucl. Instrum. Meth. A},
    pages = {250--303},
    reportnumber = {SLAC-PUB-9350, FERMILAB-PUB-03-339, CERN-IT-2002-003},
    title = {{GEANT4 - A Simulation Toolkit}},
    volume = {506},
    year = {2003}
}

@article{Allison:2006ve,
    author = {Allison, John and others},
    doi = {10.1109/TNS.2006.869826},
    journal = {IEEE Trans. Nucl. Sci.},
    pages = {270},
    reportnumber = {SLAC-PUB-11870},
    title = {{Geant4 developments and applications}},
    volume = {53},
    year = {2006}
}

@article{Allison:2016lfl,
    author = {Allison, J. and others},
    doi = {10.1016/j.nima.2016.06.125},
    journal = {Nucl. Instrum. Meth. A},
    pages = {186--225},
    reportnumber = {FERMILAB-PUB-16-447-CD},
    title = {{Recent developments in Geant4}},
    volume = {835},
    year = {2016}
}

@misc{galelli_2026_23736870,
    author = {Galelli, Claudio},
    doi = {10.5281/zenodo.23736870},
    month = {October},
    note = {Version v2.0.0, Zenodo},
    publisher = {Zenodo},
    title = {{primus-paleo}: simulation and track-identification framework for cosmic-ray paleo-detectors},
    url = {https://doi.org/10.5281/zenodo.23736870},
    version = {v2.0.0},
    year = {2026}
}

@article{Galelli:2025gss,
    archiveprefix = {arXiv},
    author = {Galelli, Claudio and Caccianiga, Lorenzo and Apollonio, Lorenzo and Magnani, Paolo and Breton, Vincent},
    doi = {10.1088/1475-7516/2026/04/023},
    eprint = {2510.23126},
    journal = {JCAP},
    pages = {023},
    primaryclass = {astro-ph.HE},
    title = {{A volcanic chronosequence as a time-resolved paleo-detector array to study the cosmic-ray flux in the late Pleistocene and Holocene}},
    volume = {04},
    year = {2026}
}

@article{Galelli:2025cwl,
    author = {Galelli, Claudio and Apollonio, Lorenzo and Magnani, Paolo and Caccianiga, Lorenzo},
    doi = {10.22323/1.501.0262},
    journal = {PoS},
    pages = {262},
    title = {{Probing Ancient Cosmic Ray Flux with Paleo-Detectors and the Launch of the PRI$\mu$S Project}},
    volume = {ICRC2025},
    year = {2025}
}

@article{PhysRevD.101.103017,
    author = {Baum, Sebastian and Edwards, Thomas D. P. and Kavanagh, Bradley J. and Stengel, Patrick and Drukier, Andrzej K. and Freese, Katherine and G{\'o}rski, Maciej and Weniger, Christoph},
    doi = {10.1103/PhysRevD.101.103017},
    issue = {10},
    journal = {Phys. Rev. D},
    month = {May},
    numpages = {19},
    pages = {103017},
    publisher = {American Physical Society},
    title = {Paleodetectors for Galactic supernova neutrinos},
    url = {https://link.aps.org/doi/10.1103/PhysRevD.101.103017},
    volume = {101},
    year = {2020}
}

@misc{Edwards:2018paleopy,
    author = {Edwards, Thomas D. P. and Kavanagh, Bradley J.},
    doi = {10.5281/zenodo.1491777},
    title = {{paleo\_detectors v1.0 [Computer Software]}},
    url = {https://github.com/tedwards2412/paleo_detectors},
    year = {2018}
}

@article{Fedynitch:2015mceq,
    archiveprefix = {arXiv},
    author = {Fedynitch, Anatoli and Engel, Ralph and Gaisser, Thomas K. and Riehn, Felix and Stanev, Todor},
    doi = {10.1051/epjconf/20159908001},
    eprint = {1503.00544},
    journal = {EPJ Web Conf.},
    pages = {08001},
    title = {{Calculation of conventional and prompt lepton fluxes at very high energy}},
    volume = {99},
    year = {2015}
}

@article{Fedynitch:2021mute,
    archiveprefix = {arXiv},
    author = {Fedynitch, Anatoli and Woodley, William and Piro, Marie-C{\'e}cile},
    doi = {10.3847/1538-4357/ac5027},
    eprint = {2109.11559},
    journal = {Astrophys. J.},
    number = {1},
    pages = {27},
    title = {{On the Accuracy of Underground Muon Intensity Calculations}},
    volume = {928},
    year = {2022}
}

@article{Woodley:2024mute,
    archiveprefix = {arXiv},
    author = {Woodley, William and Fedynitch, Anatoli and Piro, Marie-C{\'e}cile},
    doi = {10.1103/PhysRevD.110.063006},
    eprint = {2406.10339},
    journal = {Phys. Rev. D},
    number = {6},
    pages = {063006},
    title = {{Cosmic ray muons in laboratories deep underground}},
    volume = {110},
    year = {2024}
}

@article{pssc.200673839,
    author = {Schwartz, K. and Lang, M. and Neumann, R. and Sorokin, M. V. and Trautmann, C. and Volkov, A. E. and Voss, K.-O.},
    doi = {https://doi.org/10.1002/pssc.200673839},
    eprint = {https://onlinelibrary.wiley.com/doi/pdf/10.1002/pssc.200673839},
    journal = {physica status solidi c},
    number = {3},
    pages = {1105-1109},
    title = {Damage creation in LiF and NaCl crystals irradiated with swift heavy ions at 8 and 300 K},
    url = {https://onlinelibrary.wiley.com/doi/abs/10.1002/pssc.200673839},
    volume = {4},
    year = {2007}
}

@article{Liu:2016JUNA,
    author = {Liu, W. P. and Li, Z. H. and He, J. J. and others},
    collaboration = {JUNA},
    doi = {10.1007/s11433-016-5785-9},
    journal = {Sci. China Phys. Mech. Astron.},
    number = {4},
    pages = {642001},
    title = {{Progress of Jinping Underground laboratory for Nuclear Astrophysics (JUNA)}},
    volume = {59},
    year = {2016}
}

@misc{galelli2026endtoendexperimentalpipelineautomated,
    archiveprefix = {arXiv},
    author = {Claudio Galelli and Alessandro Testi and Lorenzo Caccianiga},
    eprint = {2610.17008},
    primaryclass = {astro-ph.HE},
    title = {An end-to-end experimental pipeline for automated track identification for paleo-detectors},
    url = {https://arxiv.org/abs/2610.17008},
    year = {2026}
}

@misc{galelli2026investigatingpasthighenergyfluxes,
    archiveprefix = {arXiv},
    author = {Claudio Galelli},
    eprint = {2609.17157},
    primaryclass = {astro-ph.HE},
    title = {Investigating past high-energy fluxes with paleo-detectors},
    url = {https://arxiv.org/abs/2609.17157},
    year = {2026}
}

@article{An_2025,
    author = {An, Fengpeng and Bai, Dong and Cai, Hanjie and Chen, Siyuan and Chen, Xurong and Duyang, Hongyue and Gao, Leyun and Ge, Shaofeng and He, Jun and Huang, Junting and Huang, Zhongkui and Ivanov, Igor and Ji, Chen and Jia, Huan and Jiang, Junjie and Kang, Xiaolin and Kim, Soo-Bong and Kong, Chuifan and Kou, Wei and Li, Qiang and Li, Qite and Liao, Jiajun and Ling, Jiajie and Liu, Cheng-En and Ma, Xinwen and Qiu, Hao and Tang, Jian and Wang, Rong and Wen, Weiqiang and Wu, Jiajun and Xiao, Jun and Xiao, Xiang and Xu, Yu and Yang, Weihua and Yang, Xiaofei and Yao, Jiangming and Yuan, Ye and Zaiba, Mushtaq and Zhang, Pengming and Zhang, Shaofeng and Zhang, Shuo and Zhao, Shihan and Zou, Liping},
    doi = {10.1088/0256-307X/42/11/110102},
    journal = {Chinese Physics Letters},
    month = {oct},
    number = {11},
    pages = {110102},
    publisher = {Chinese Physical Society and IOP Publishing Ltd},
    title = {High-Precision Physics Experiments at Huizhou Large-Scale Scientific Facilities},
    url = {https://doi.org/10.1088/0256-307X/42/11/110102},
    volume = {42},
    year = {2025}
}

\end{document}